\documentclass[sigconf]{acmart}

\usepackage{multirow}
\usepackage{graphicx}
\usepackage{subcaption}
\usepackage[table]{xcolor}
\usepackage{enumitem}
\usepackage{placeins}
\usepackage{amsthm}
\newtheorem{property}{Property}[section]

\AtBeginDocument{%
  }

\copyrightyear{2027}
\acmYear{2027}
\setcopyright{cc}
\setcctype{by}
\acmConference[WSDM '27]{Proceedings of the Twentieth ACM International Conference on Web Search and Data Mining}{February 15--19, 2027}{Hong Kong, China}
\acmBooktitle{Proceedings of the Twentieth ACM International Conference on Web Search and Data Mining (WSDM '27), February 15--19, 2027, Hong Kong, China}
\acmDOI{10.1145/3862322.3863413}
\acmISBN{979-8-4007-3117-4/2027/02}

\begin{document}

\title[Code$\times$KT]{\texorpdfstring{Code$\times$KT}{Code\times KT}: A Unified Framework for Programming Knowledge Tracing by Bridging Code Semantics and Collaborative Signals}

\author{Shuaishuai Zu}
\orcid{0000-0003-4273-4240}
\email{zushuaishuai@ruc.edu.cn}
\affiliation{%
  \institution{Renmin University of China}
  \city{Beijing}
  \country{China}}

\author{Jihao Zhao}
\orcid{0009-0006-6119-1682}
\email{zhaojihao@ruc.edu.cn}
\affiliation{%
  \institution{Renmin University of China}
  \city{Beijing}
  \country{China}}

\author{Biao Qin}
\orcid{0000-0002-4304-675X}
\correspondingauthor
\email{qinbiao@ruc.edu.cn}
\affiliation{%
  \institution{Renmin University of China}
  \city{Beijing}
  \country{China}}

\renewcommand{\shortauthors}{Shuaishuai Zu, Jihao Zhao, and Biao Qin}

\begin{abstract}
Programming Knowledge Tracing (PKT) aims to predict students' performance for given programming questions based on their historical code submission trajectories.
Recently, PKT studies have incorporated Large Language Models (LLMs) for extracting code's semantic information and understanding students' behavioral patterns.
However, these methods often overlook the explicit refinement in iterative submissions and fail to effectively fuse implicit collaborative behavioral signals learned by ID embeddings. 
To bridge this gap,  we propose \textbf{Code$\times$KT}, a unified framework that synergistically combines the strengths of LLMs in encoding \textbf{Code} semantic information and conventional \textbf{KT} methods in capturing collaborative signals.
Specifically, we first propose a Dynamic Code Warping (DCW) metric to quantify semantic distance between adjacent code submissions.
Next, building on this metric, a token reweighting module is developed to amplify meaningful "delta" information under the guidance of our designed DCW-based regularization loss.
% We then devise a Question-Aware Rotary Position Embedding mechanism to effectively inject collaborative signals from ID embeddings into the attention distribution. 
Then, to incorporate implicit collaborative signals encoded in ID embeddings, we propose a Question-Aware Rotary Position Embedding (QRoPE) mechanism that directly injects these signals into downstream attention computation.
We theoretically reveal the desirable properties of DCW and QRoPE, and prove the effectiveness of the DCW-based regularization loss via gradient analysis.
Experimental results on four real-world datasets show that Code$\times$KT enables four mainstream KT models to achieve new state-of-the-art performance.
\end{abstract}

%    <concept>
%        <concept_id>10010405.10010489</concept_id>
%        <concept_desc>Applied computing~Education</concept_desc>
%        <concept_significance>300</concept_significance>
%        </concept>
%    <concept>
%        <concept_id>10010147.10010178.10010179.10003352</concept_id>
%        <concept_desc>Computing methodologies~Information extraction</concept_desc>
%        <concept_significance>300</concept_significance>
%        </concept>
%  </ccs2012>

% \ccsdesc[300]{Applied computing~Education}
% \ccsdesc[300]{Computing methodologies~Information extraction}




\maketitle
\section{Introduction}
% The proliferation of web-based online programming platforms~\cite{kim2025sqkt} (e.g., LeetCode, Codeforces) has transformed computer science education by enabling large-scale automated assessment and personalized feedback, and by continuously generating rich multimedia learning interactions that couple source code, natural language problem descriptions, execution feedback, and temporal interaction behaviors. 
The proliferation of web-based online programming platforms~\cite{kim2025sqkt} (e.g., LeetCode, Codeforces) has transformed computer science education by enabling large-scale automated assessment.
These platforms continuously record interaction logs that intertwine problem with students' code submissions and execution feedback over time, making programming performance prediction a critical web mining task for personalized recommendation and adaptive learning.
The core of these intelligent tutoring web systems lies in Knowledge Tracing (KT), which models students’ evolving knowledge states from their interaction histories to predict future performance on subsequent questions~\cite{dkt, shen2024survey}. Conventional KT methods typically follow two steps: (1) assigning each question a unique identifier (ID) and mapping it to a trainable embedding vector, and (2) learning these embeddings with the objective of predicting students’ future responses (e.g., correctness) to upcoming questions. In this way, ID embeddings can learn the collaborative signals~\cite{ge2026ddgcl} such as shared underlying knowledge concepts and prerequisite relations among questions~\cite{zhou2025disentangled,yan2025mokgnn}.
Unlike conventional KT which primarily relies on question IDs, Programming Knowledge Tracing (PKT) analyses the rich textual information available in interactive code submissions to better understand a student's knowledge state.
% The key difference is that PKT analyzes the source code itself to better understand a student's knowledge state, rather than just treating each question as a simple identifier.
Earlier PKT methods generally utilize Abstract Syntax Trees (ASTs)~\cite{zhang2019novel} to extract structural features from code~\cite{liang2022help}, leaving the rich semantic information in code underexplored. 
% owever, such structural representations fall short in capturing the rich semantic meaning of code, limiting their ability to model students' cognitive evolution across submissions.
% However, these methods rely solely on hand-crafted structural features, 
% leaving the rich semantic information in code underexplored.
 
% Recently, research has shifted towards using Large Language Models (LLMs)~\cite{naveed2025comprehensive} to capture the semantic information of these submissions.

\begin{figure}[!t]
    \centering
\includegraphics[width=0.9\linewidth]{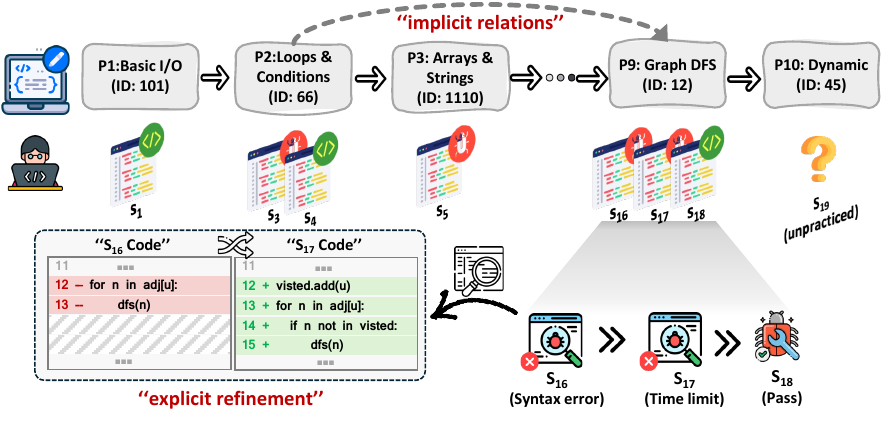}
    \Description{A programming knowledge tracing example. The left side shows a student's code changing across consecutive submissions, and the right side shows implicit relations among questions with different IDs.}
    \caption{Illustrative PKT: explicit refinement between consecutive submissions and implicit relations across IDs.}
    \label{fig:intro}
\end{figure}

Recently, researchers have shifted towards using Large Language Models (LLMs)~\cite{naveed2025comprehensive} for the PKT task, with these approaches broadly categorized into two paradigms. 
The first paradigm uses LLMs as semantic encoders to extract high-level representations from code submissions~\cite{liu2022open, gao2025denoising, duan2025test}.
While these methods effectively preserve the global meaning of each submission, they often compromise the local "delta" information between consecutive attempts, leading to the loss of explicit fine-grained details. 
As illustrated in Figure~\ref{fig:intro}, learning to program is a dynamic process of "trial and error," where students make incremental modifications to fix bugs or optimize complexity (e.g., the explicit refinement from $s_{16}$ to $s_{17}$). Capturing such "delta" information is as crucial as the code itself, for it provides critical signals to reveal students' cognitive levels that individual code submissions simply cannot provide~\cite{gao2025denoising, duan2025test}. 
The second paradigm employs LLMs to understand students' programming behaviors by transforming coding histories into textual input prompts for performance reasoning~\cite{coderagent2024, agent4edu2024}.
% However, due to context length limitations and redundant content, they struggle with processing lengthy student behavior sequences and capturing implicit behavioral signals. 
However, due to context length limitations and redundant content, they struggle with processing lengthy students' behavior sequences. 
For instance, in Figure~\ref{fig:intro}, the latent prerequisite dependency between P2 (Loops \& Conditions) and P9 (Graph DFS) represents an implicit relations—even though the two questions appear low semantic similarity, the collaborative signal reveals that mastering P2 is often a prerequisite for succeeding in P9.
% Although these studies have substantiated that LLMs can be imbued with reasoning capabilities, they neglect the strengths of established KT models in capturing these implicit behavioral signals for further improving predictive performance.
Crucially, while these studies~\cite{coderagent2024,wei2024llmrec} have substantiated that LLMs can be imbued with reasoning capabilities, they often fail to capture the implicit collaborative knowledge embedded in long historical interaction behaviors—a non-negligible strength of established KT models.
% \vspace{-20pt}
% To bridge these gaps, we propose Code$\times$KT, a novel code-based textual and collaborative semantic Fusion framework for PKT. 
% To bridge these gaps, we propose Code$\times$KT, a novel PKT framework that combines the complementary strengths of conventional KT in capturing collaborative information and LLMs in encoding semantic information.
% To bridge these gaps, we propose Code$\times$KT, a novel framework that combines the complementary strengths of conventional KT in capturing collaborative information and LLMs in encoding semantic code information for PKT.

To bridge these gaps, we propose \textbf{Code$\times$KT}, a novel PKT framework that synergistically combines the complementary strengths of LLMs in encoding \textbf{Code} semantic information with conventional \textbf{KT} models in capturing collaborative signals.
% To achieve this, we first introduce a Dynamic Time Warping (DTW)~\cite{rakthanmanon2012searching}-based measurement to quantify the semantic distance between consecutive code submissions.
To achieve this, we first design a Dynamic Code Warping (DCW) metric, inspired by Dynamic Time Warping (DTW)~\cite{rakthanmanon2012searching}, to quantify the semantic distance between consecutive code submissions.
By treating code tokens as temporal sequences, DCW naturally accommodates the non-linear modifications inherent in iterative programming, e.g. insertions and deletions.
Second, we propose a Token Reweighting Module (TRM) that dynamically assigns importance scores of each token within each code submission.
Under the guidance of our designed DCW-based regularization loss, TRM ensures that the compressed code embeddings—encoded from variable-length textual submission—preserve more explicit "delta" information reflecting cognitive evolution between consecutive attempts.
% Third, we modulate Rotary Position Embedding~\cite{su2024roformer} (RoPE) and propose a Question-Aware RoPE (QRoPE) mechanism, which injects implicit collaborative signals from ID embeddings into the attention computation.
Third, inspired by Rotary Position Embedding~\cite{su2024roformer} (RoPE), we propose a Question-Aware RoPE (QRoPE) mechanism that injects implicit collaborative signals encoded in ID embeddings into the downstream attention computation.
Specifically, ID embeddings of questions are projected into modulation factors that rescale the amplitude of rotated vectors across different frequency subspaces, thereby dynamically adjusting attention weights to emphasize historically relevant submissions.
% In this way, we achieve code-based textual and collaborative semantic fusion, distinguishing from common strategies such as concatenation or element-wise addition that often lead to modalities conflict~\cite{li2024multimodal}.
In this way, we effectively achieve code-based textual and collaborative semantic fusion, thereby circumventing the modality conflicts often inherent in shallow strategies (e.g., addition)~\cite{li2024multimodal}.
Our main contributions are summarized as follows:
\begin{itemize}
% \item We propose a semantic distance metric DCW to quantify refinements between consecutive code submissions, along with a TRM that amplifies meaningful "delta" information guided by our DCW-based regularization loss.
\item We propose DCW, a semantic distance metric to quantify refinements between consecutive submissions, along with a TRM that amplifies meaningful "delta" information through our DCW-based regularization loss.
\item We design a QRoPE mechanism that injects implicit collaborative signals from ID embeddings into attention computation, enabling deep fusion of code semantic and collaborative behavioral information.
% \item We provide theoretical analysis showing that DCW satisfies \textit{Semantic Sensitivity} and \textit{Surface Robustness} properties for measuring code semantic change, QRoPE achieves \textit{Behavioral–Positional Decoupling} without interfering with positional encoding, and the regularization loss provably drives learned embeddings to preserve proportional semantic distances via gradient analysis.

% \item We develop theoretical studies to reveal that DCW holds two desirable properties for measuring code semantic change, QRoPE achieves decoupling of behavioral and positional encodings, and the designed regularization loss provably drives learned embeddings to preserve proportional semantic distances.

\item We develop theoretical analysis to reveal the desirable properties of designed DCW for measuring code semantic change and QRoPE for separating behavioral and positional encodings, and to formally prove that the regularization loss drives learned code embeddings to preserve semantic distances.

% \item We present Code$\times$KT, a generalizable framework that can be seamlessly integrated into existing attention-based KT backbones, unlocking their potential in PKT tasks. Experiments on four real-world datasets with four KT backbones demonstrate consistent improvements over state-of-the-art baselines.
% \item We propose Code$\times$KT, a novel framework that can be seamlessly implemented on mainstream attention-based KT backbones for PKT. Extensive experiments on four real-world datasets demonstrate that Code$\times$KT consistently yields significant performance gains across implemented models, showcasing its robust effectiveness and generalizability.
% \item We propose Code$\times$KT, a generalizable framework that serves as a bridge for adapting mainstream attention-based KT models to PKT. Extensive experiments on four real-world datasets demonstrate that Code$\times$KT consistently yields significant performance gains across implemented models, showcasing its robust effectiveness and generalizability.
\item We propose Code$\times$KT, a generalizable framework that serves as a bridge for adapting mainstream attention-based KT models to PKT. Extensive experiments on four real-world datasets verify that Code$\times$KT consistently yields significant performance gains across all implemented KT models, thereby establishing new state-of-the-art performance.
\end{itemize}

\section{Related Work}
% \subsection{Knowledge Tracing}
KT aims to track students' evolving knowledge states to predict future performance based on their historical interaction sequences~\cite{survey}.
% Early research was dominated by Bayesian Knowledge Tracing~\cite{bkt} that models the learner's mastery level as a Hidden Markov Model~\cite{hmm}.
% The advent of deep learning revolutionized KT by enabling the modeling of complex temporal dynamics. 
The advent of deep learning revolutionized KT by employing complex model structures to capture temporal dynamics, including RNNs~\cite{yu2019review, atkt,dkt}, graph neural networks~\cite{wu2020comprehensive, gkt}, attention mechanisms~\cite{sakt, akt, folibikt, zhou2025disentangled}.
Crucially, the effectiveness of these models is largely attributed to their ability to successfully encapsulate implicit collaborative signals (e.g., question difficulty and prerequisites structure)~\cite{sparse-kt, zhou2025disentangled} into learnable ID embeddings from interaction sequences.
However, when transplanted to the programming domain, this reliance on discrete IDs leads to "semantic blindness," failing to leverage the explicit code context that is beneficial for diagnosing programming learning process.

% \subsection{Programming Knowledge Tracing}
Unlike KT, PKT faces the challenge of understanding complex, open-ended source code submissions. Early approaches to PKT focused on extracting structural features from code~\cite{liang2022help}, utilizing representations such as Abstract Syntax Trees (ASTs)~\cite{zhang2019novel} to capture syntactic correctness and logical flow~\cite{shi2022code, li2022pst}. These methods, while effective for syntax analysis, often struggled to capture the deeper semantic intent and functional logic.
With the rapid advancement of LLMs, they have been widely integrated into recent PKT methods. These methods can be broadly categorized into two paradigms. 
The first category leverages LLM for encoding textual code submissions to facilitate subsequent sequential modeling.
For instance, SQKT~\cite{kim2025sqkt} incorporates LLM-encoded student questions to capture confusion and learning intent; CEKT~\cite{sun2025harnessing} leverages code domain-specific insights by prompting LLMs with programming-related knowledge to enhance code representations; Coda~\cite{gao2025denoising} applies graph-based denoising to code content before encoding. The second category directly harnesses the reasoning capabilities of LLMs for long-term temporal modeling. Representative works include CoderAgent~\cite{coderagent2024} and Agent4Edu~\cite{agent4edu2024}, which simulate student behaviors by prompting LLMs with textual descriptions of coding trajectories. 
% Different from the aforementioned studies, our Code$\times$KT not only capitalizes on the implicit collaborative signals learned by well-established ID-based KT models, but also leverages the semantic understanding capabilities of LLMs. Crucially, Code$\times$KT explicitly models the iterative refinement trajectories through DTW-based measurement and injects behavioral signals into attention computation via RoPE modulation.
% However, aforementioned studies fail to leverage the explicit "delta" information that reflects students' cognitive trajectories and to further fuse the implicit collaborative signals learned from ID-based interaction sequences.
However, due to the significant semantic gap between LLM-encoded code embeddings and ID-based embeddings, aforementioned studies fail to leverage the explicit "delta" information that reflects students' cognitive trajectories and to further fuse the implicit collaborative signals learned from ID-based interaction sequences.

\section{Method}
\subsection{Problem Definition}
Given a student's learning sequence of $T$ interactions, we define each interaction as a triplet $(q_t, s_t, r_t)$, where $q_t$ denotes the question practiced at timestamp $t$, $s_t$ represents the textual code submission (a variable-length text sequence), and $r_t \in \{0, 1\}$ indicates the student's response correctness ($r_t=1$ if the submission passes all test cases, and $r_t=0$ otherwise). Given the historical interaction sequence $(q_{1:t}, s_{1:t}, r_{1:t})$ and the next problem $q_{t+1}$, the objective of PKT is to estimate the probability that the student will correctly solve $q_{t+1}$, which can be formalized as:
\begin{equation}
    P(r_{t+1}=1 \mid q_{1:t}, s_{1:t}, r_{1:t}; q_{t+1}) 
\end{equation}
% Notably, in programming scenarios, a student often submits code for the same question multiple times; thus, $q_{t+1}$, $q_t$ and $q_{t-1}$ may represent the same question ID, where the evolutionary trajectory is crucial for accurate performance prediction. For clarity of exposition regarding the iterative refinement process, we describe our methodology under the premise that $s_{t-1}$ and $s_t$ are consecutive submissions for the same question.
Notably, in programming scenarios, a student often submits code for the same question multiple times; thus, for clarity of exposition regarding the iterative refinement process, we describe our methodology under the premise that $s_{t-1}$, $s_t$ and $s_{t+1}$ are consecutive submissions for the same question at multiple timestamps (i.e., $q_{t-1} = q_t = q_{t+1}$)..
% of $s_t$ from $s_{t-1}$ reveals the student's incremental cognitive refinement. 
% Unlike conventional KT that relies on discrete IDs $(q_t, r_t)$, PKT can extract and leverage semantic information from the code submissions $s_t$. 

\begin{figure}
    \centering
\includegraphics[width=1\linewidth]{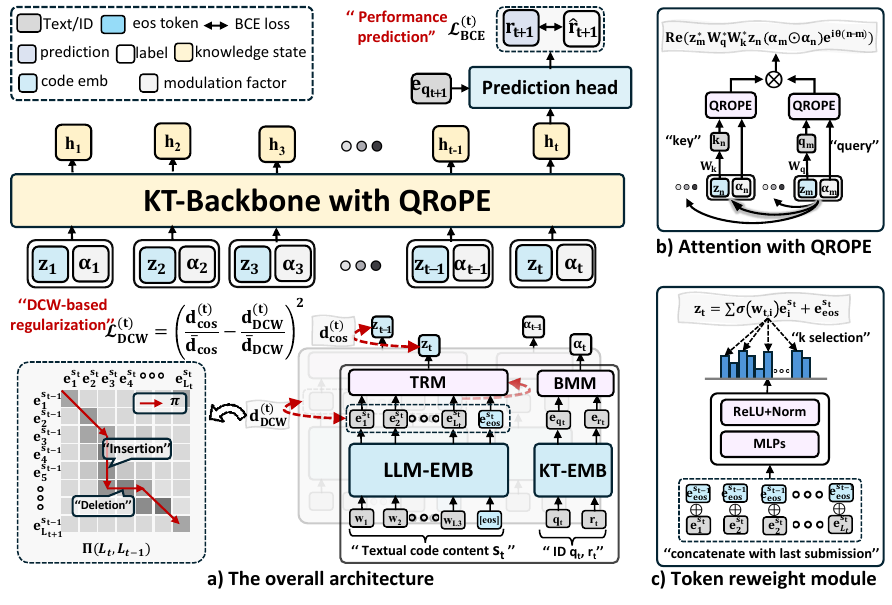}
    \Description{Overview of the Code times KT framework, showing a frozen language-model encoder, the token reweighting module guided by Dynamic Code Warping, and Question-Aware Rotary Position Embedding that injects collaborative signals into attention.}
    \caption{The overall framework of our Code$\times$KT.}
    \label{fig:placeholder}
\end{figure}
\subsection{Framework of Code$\times$KT}
In this section, we present the framework of Code$\times$KT. As illustrated in Figure~\ref{fig:placeholder}, Code$\times$KT employs a KT-EMB to map question and response IDs into learnable embeddings $\mathbf{e}_q, \mathbf{e}_r$ for capturing implicit collaborative signals (e.g., question difficulty, prerequisite structure~\cite{zhou2025disentangled}) and utilizes a frozen LLM-EMB to encode token-level representations $\mathbf{E}_t \in \mathbf{R}^{L_t \times d_s}$ from each code submission $s_t=\{w_1,w_2,\cdots,w_{L_t},[eos]\}$, where $L_t$ is the code length and $d_s$ is the embedding dimension.
% In order to capture iterative explicit refinement trajectories and fuse implicit collaborative behavioral signals, 
First, we innovatively adapt DCW to quantify semantic distances between consecutive code submissions $s_{t-1}$ and $s_t$.
Next, we propose the TRM and combine it with designed regularization loss to preserve the evolutionary "delta" information for compressed code embeddings $\mathbf{z}_{t-1}$ and $\mathbf{z}_t$.
Then, we inject implicit behavioral signals into the attention computation by utilizing modulation factors $\mathbf{\alpha}_t$ generated from ID embeddings.
% This enables deep fusion of collaborative patterns and code semantics without requiring complex modality alignment modules.
Finally, the prediction $\hat{r}_{t+1}$ is made from the knowledge state $h_t$ and the question embedding $\mathbf{e}_{q_{t+1}}$.

\subsubsection{DCW-based Trajectory Modeling}
\label{theory_dcw}
To explicitly model the iterative refinement process, we propose three synergistic components: semantic distance metric DCW, a trainable TRM, and a semantics-aware DCW-based regularization loss.
% First, we introduce a novel application of DTW to quantify semantic distances between code submissions—a metric traditionally employed for time-series alignment but, to our best knowledge, never before applied to measure textual semantic similarity.
First, inspired by Dynamic Time Warping--a metric traditionally employed for time-series alignment, we design a new metric DCW to quantify semantic distances between code submissions.
% we introduce a novel application of DTW to quantify semantic distances between code submissions—a metric traditionally employed for time-series alignment but, to our best knowledge, never before applied to measure textual semantic similarity.
Unlike DTW, which operates on sequences of continuous numerical values, the key insight of our DCW is to treat each code submission as a sequence of token embeddings and to use cosine distance to capture semantic relationships between high-dimensional token embeddings.
In this way, DCW naturally accommodates the non-linear distortions (e.g., insertions, deletions) inherent in iterative programming.
For consecutive submissions $s_{t-1}$ and $s_{t}$ with token-level embeddings $\mathbf{E}_{s_{t-1}} = [\mathbf{e}^{s_{t-1}}_1, \ldots, \mathbf{e}^{s_{t-1}}_{L_{t-1}}, \mathbf{e}^{s_{t-1}}_{eos}]$ and $\mathbf{E}_{s_{t}} = [\mathbf{e}^{s_{t}}_1, \ldots, \mathbf{e}^{s_{t}}_{L_{t}}, \mathbf{e}^{s_{t}}_{eos}]$ encoded from the frozen LLM-EMB (where $\mathbf{e}^{s_t}_{eos}$ denotes the end-of-sequence token embedding that generally serves as the global meaning of submission $s_t$), we compute:
\begin{align}
    d_{DCW}^{(t)} &= \text{DCW}(\mathbf{E}_{s_{t-1}}, \mathbf{E}_{s_{t}}) \\\nonumber
     &= \min_{\pi \in \Pi(L_{t-1}, L_{t})} \sum_{(i,j) \in \pi} d(\mathbf{e}^{s_{t-1}}_i, \mathbf{e}^{s_{t}}_j),
\end{align}
where $d(\mathbf{e}^{s_{t-1}}_i, \mathbf{e}^{s_{t}}_j) = 1 - \cos(\mathbf{e}^{s_{t-1}}_i, \mathbf{e}^{s_{t}}_j)$ is the cosine distance between tokens, and $\Pi(L_{t-1}, L_{t})$ denotes the set of valid alignment paths satisfying constraints. Critically, $d_{DCW}^{(t)}$ is computed once using the code embeddings and can be cached during preprocessing, avoiding the computational cost during training. Unlike widely-used Levenshtein Distance~\cite{yujian2007normalized} which penalizes any positional shift, $d_{\mathrm{DCW}}$ enjoys the following two desirable properties that make it better suited for measuring semantic change. Formal proofs are given in Section~\ref{sec:theory}.
\begin{property}\label{prop:semantic_sensitivity} (Semantic Sensitivity). Under an embedding-separation assumption, semantics-relevant edits---such as inserting or removing novel tokens---cause $d_{\mathrm{DCW}}^{(t)}$ to grow with both the number of such tokens and their semantic deviation.
\end{property}
% \begin{property}\label{prop:surface_robustness} (Surface Robustness). Semantics-irrelevant edits---such as local formatting changes or identifier renamings---leave $d_{\mathrm{DCW}}^{(t)}$ largely unchanged.
% \end{property}
\begin{property}\label{prop:surface_robustness} (Surface Robustness). Under local contextual-similarity assumptions, semantics-irrelevant edits---such as local formatting changes or identifier renamings---make $d_{\mathrm{DCW}}^{(t)}$ scale mildly with the extent of such edits.
\end{property}
% exhibit limited variation in $d_{\mathrm{DCW}}^{(t)}$

% Then, not all code tokens contribute equally to reflect cognitive states—keywords and algorithmic structures are more indicative of knowledge evolution than syntactic tokens (e.g., brackets, whitespace, comments).
Recognizing that code tokens contribute unevenly to reflecting cognitive states—where algorithmic structures are more indicative of knowledge evolution than syntactic noise (e.g., brackets).
To capture this heterogeneity and amplify the meaningful "delta" information between consecutive submissions for compressed code embeddings, we introduce a trainable TRM that dynamically assigns importance scores to tokens based on their context and inter-submission dependencies. For submission $s_t$, we obtain its token embeddings $\mathbf{E}_{s_t} = [\mathbf{e}^{s_{t}}_1, \ldots, \mathbf{e}^{s_{t}}_{L_t}, \mathbf{e}^{s_t}_{eos}]$ from the frozen LLM-EMB and transmit it into TRM.
% Within it, we first concatenate each token embedding $\mathbf{e}^{s_t}_{i}$ with the global meaning of the previous submission $\mathbf{e}^{s_{t-1}}_{eos}$: $\mathbf{x}_{t,i} = [\mathbf{e}^{s_t}_{i}; \mathbf{e}^{s_{t-1}}_{eos}] \in \mathbf{R}^{2d_s}$.
We first integrate the global meaning of previous submission $\mathbf{e}^{s_{t-1}}_{eos}$ with each token embedding $\mathbf{e}^{s_t}_{i}$: 
% $\mathbf{x}_{t,i} = [\mathbf{e}^{s_t}_{i}; \mathbf{e}^{s_{t-1}}_{eos}] \in \mathbf{R}^{2d_s}$.
\begin{align}
     \mathbf{x}_{t,i} = [\mathbf{e}^{s_t}_{i}; \mathbf{e}^{s_{t-1}}_{eos}] \in \mathbf{R}^{2d_s}.
\end{align}

Then, to capture the important refinement signal, we then feed $\mathbf{x}_{t,i}$ into a multi-layer MLPs with ReLU activations:
\begin{align}
    w_{t,i} = \text{ReLU(Norm((MLPs}(\mathbf{x}_{t,i}))),
\end{align}
where $w_{t,i}\in [0,1]$ denotes the importance scores of $i$-th token $e^{s_t}_i$. Next, we employ a top-$k$ selection strategy to acquire a semantically salient tokens set  $\text{TopK}(w_{t, k})$, and compressed code embedding $\mathbf{z}_t$ for $s_t$ is computed as:
\begin{align}
    \mathbf{z}_t= \sum_{i \in \text{TopK}(w_t, k)} \frac{\exp(w_{t,i})}{\sum_{j \in \text{TopK}(w_{t, k})} \exp(w_{t,j})} \cdot \mathbf{e}^{s_t}_{i},
\end{align}
where $\text{TopK}(w_{t, k})$ returns the indices of the $k$ tokens with highest scores. The top-$k$ strategy not only improves computational efficiency but also serves as a form of attention dropout, preventing the model from over-relying on noisy tokens. Finally, we combine $\mathbf{z}_t$ with global meaning token $\mathbf{e}^{s_{t}}_{eos}$ for current submission to obtain the code embedding of $s_t$:
\begin{align}
    \mathbf{z}_t = \mathbf{z}_t + \mathbf{e}^{s_{t}}_{eos}.
\end{align}

% Importantly, the weights $w_{t,i}$ learned by this module are also used to enhance the DTW distance computation in an end-to-end manner, ensuring that semantically salient tokens contribute more to the distance metric. 

Crucially, to make $\text{TRM}$ explicitly capture semantically salient tokens, we enforce the learned $\{\mathbf{z}_i\}_{i=1}^{i=T}$ to preserve corresponding DCW distances. Let $d_{cos}^{(t)} = 1 - \frac{\mathbf{z}_{t-1} \cdot \mathbf{z}_{t}}{\|\mathbf{z}_{t-1}\| \|\mathbf{z}_{t}\|}$ denote the cosine distance between consecutive code embeddings. Our designed regularization loss $\mathcal{L}_{DCW}$ enforces proportional preservation:
% \begin{align}
%    \mathcal{L}_{DCW} = \frac{1}{T-1} \sum_{t=2}^{T} \left( \frac{d_{cos}^{(t)}}{\bar{d}_{cos}} - \frac{d_{DCW}^{(t)}}{\bar{d}_{DCW}} \right)^2,
% \end{align}
% where $\bar{d}_{cos}=\frac{1}{T-1}\sum_{t} d_{cos}^{(t)}$ and $\bar{d}_{DCW}=\frac{1}{T-1}\sum_t d_{DCW}^{(t)}$ are normalizing factors. 
\begin{align}
   \mathcal{L}_{DCW} = \frac{1}{T-1} \sum_{t=2}^{T} \left( \frac{d_{cos}^{(t)}}{\mathrm{sg}[\bar{d}_{cos}]} - \frac{d_{DCW}^{(t)}}{\bar{d}_{DCW}} \right)^2,
\end{align}
where $\bar{d}_{cos}=\frac{1}{T-1}\sum_{t} d_{cos}^{(t)}$ and $\bar{d}_{DCW}=\frac{1}{T-1}\sum_t d_{DCW}^{(t)}$ are normalizing factors, and $\mathrm{sg}[\cdot]$ denotes the stop-gradient operation that treats its argument as a constant during backpropagation. This design prevents the gradient of $d_{cos}^{(t)}$ from propagating through $\bar{d}_{cos}$ to other pairs, avoiding undesired cross-pair gradient interference.
This regularization loss ensures that the evolutionary "delta" information between consecutive submissions is maintained in semantic code embeddings. The following proposition characterizes the geometry induced by $\mathcal{L}_{DCW}$.
 % We provide a detailed theoretical analysis of this loss in \textbf{Appendix}~\ref{analysis of dtw}.
% \begin{theorem} (Proportional Geometric Preservation). Assume $d_{\mathrm{DCW}}^{(t)}$ > 0 for all $t = 2,\dots,T$ and $\bar{d}_{\cos} > 0$. Optimizing $\mathcal{L}_{\mathrm{DCW}}$ drives the learned embeddings $\{\mathbf{z}_t\}_{t=1}^T$ toward configuration where the distances between consecutive learned embeddings are proportional to DCW distances. There exists $c > 0$ such that $d_{\cos}^{(t)} = c\cdot d_{\mathrm{DCW}}^{(t)}$ for all $t = 2,\dots,T$.
% \end{theorem}
\begin{proposition}\label{prop:geometric_preservation} (Proportional Geometric Preservation). Assume $d_{\mathrm{DCW}}^{(t)} > 0$ for all $t = 2,\dots,T$ and $\bar{d}_{\cos} > 0$. If $\mathcal{L}_{\mathrm{DCW}}$ reaches zero, then there exists $c>0$ such that $d_{\cos}^{(t)} = c\cdot d_{\mathrm{DCW}}^{(t)}$ for all $t = 2,\dots,T$. Conversely, any feasible embedding configuration satisfying this proportionality condition achieves $\mathcal{L}_{\mathrm{DCW}}=0$.
\end{proposition}
\begin{proof}[Proof of Proposition~\ref{prop:geometric_preservation}]
Let
\begin{align}
\Delta_t=\frac{d_{\cos}^{(t)}}{\bar{d}_{\cos}}-\frac{d_{\mathrm{DCW}}^{(t)}}{\bar{d}_{\mathrm{DCW}}}.
\end{align}
Since $\mathcal{L}_{\mathrm{DCW}}=\frac{1}{T-1}\sum_{t=2}^{T}\Delta_t^2$ is a sum of non-negative terms, $\mathcal{L}_{\mathrm{DCW}}=0$ holds if and only if $\Delta_t=0$ for every $t=2,\dots,T$, i.e.,
\begin{align}
   \frac{d_{\cos}^{(t)}}{\bar{d}_{\cos}} = \frac{d_{\mathrm{DCW}}^{(t)}}{\bar{d}_{\mathrm{DCW}}}, \qquad \forall\, t = 2,\dots,T.
\end{align}
Setting $c = \bar{d}_{\cos}/\bar{d}_{\mathrm{DCW}} > 0$ gives $d_{\cos}^{(t)} = c\cdot d_{\mathrm{DCW}}^{(t)}$ for all consecutive pairs.
Conversely, if this proportionality holds, the two normalized distance profiles are identical and every $\Delta_t$ is zero, which immediately gives $\mathcal{L}_{\mathrm{DCW}}=0$.
Because $\mathrm{sg}[\bar{d}_{\cos}]$ is treated as a constant during backpropagation, the derivative with respect to each pairwise learned distance is
\begin{align}
\frac{\partial \mathcal{L}_{\mathrm{DCW}}}{\partial d_{\cos}^{(t)}}=\frac{2\Delta_t}{(T-1)\bar{d}_{\cos}},
\end{align}
so gradient descent decreases pairwise distances whose normalized value is too large and increases those whose normalized value is too small, providing direct negative feedback toward proportional preservation. $\square$
\end{proof}
% Proposition~\ref{prop:geometric_preservation} shows that $\mathcal{L}_{DCW}$ does not force the learned embedding distances to match DCW distances in absolute scale; instead, it encourages the relative distance profile of learned code embeddings to preserve the relative semantic trajectory measured by DCW.
Proposition~\ref{prop:geometric_preservation} shows that $\mathcal{L}_{DCW}$ encourages the relative distance profile of learned code embeddings to preserve the relative semantic trajectory measured by DCW.

\subsubsection{Question-Aware Rotary Position Embedding Mechanism}
Having established a mechanism to preserve code evolution trajectories, we now address the second challenge: how to effectively fuse code embeddings with collaborative ID embeddings. Standard fusion strategies (concatenation or addition) often result in information conflict or feature dominance. We propose to inject implicit collaborative signals directly into the attention mechanism via modulated RoPE. We provide detailed ablation results comparing our method with other common fusion strategies in \textbf{Subsection}~\ref{sec:appendix_fusion}. To the best of our knowledge, this is the first work to modify positional encoding way RoPE from LLM for information fusion in PKT.

To highlight the difference, we first present the standard attention computation in attention-based KT backbones~\cite{akt}, then review RoPE and demonstrate our modulation. In standard attention-based KT models (without RoPE), the attention weight between positions $m$ and $n$ is computed from the inner product $\mathbf{q}_m^T \mathbf{k}_n$, where $\mathbf{q}_m = \mathbf{W}_q \mathbf{z}_m$ and $\mathbf{k}_n = \mathbf{W}_k \mathbf{z}_n$ are the query and key at positions $m$ and $n$ respectively, with $\mathbf{z}_m, \mathbf{z}_n$ being the input code embeddings at timestamps $m$ and $n$. The attention weight depends on both the input embeddings and their absolute positions (typically through added positional embeddings). Note that for real-valued space, the transpose $(\cdot)^T$ is equivalent to the Hermitian conjugate $(\cdot)^*$; we use $(\cdot)^*$ in RoPE formulations to emphasize the complex-valued nature of the rotated space. 
RoPE encodes relative position information through rotation matrices. The key insight is to divide the $|L|$-dimensional space into $|L|/2$ pairs, where each pair $(2\ell-1, 2\ell)$ for $\ell = 0, 1, \ldots, |L|/2-1$ is rotated by a 2D rotation matrix with frequency $\theta_\ell$. This pairing structure is fundamental: since each rotation matrix operates on 2 dimensions, a $|L|$-dimensional vector requires $|L|/2$ rotation frequencies.
RoPE employs the following space transformations for positions $m$ and $n$:
\begin{align}
 \text{Re}(\mathbf{q}_m^* \mathbf{k}_n) =\text{Re}(\mathbf{z}_m^* \mathbf{W}_q^* \mathbf{W}_k \mathbf{z}_n \mathbf{e}^{i \boldsymbol{\theta}(n-m)}),
\end{align}
where $\text{Re}(\cdot)$ denotes taking the real part of the inner product and is the numerator of the attention score, $\mathbf{q}_m$ and $\mathbf{k}_n$ are corresponding query and key, $\boldsymbol{\theta}$ contains frequency parameters $\theta_\ell = b^{-2\ell/|L|}$ (with base $b = 10,000$), controlling the rotation frequency for the $\ell$-th dimension pair $(2\ell-1, 2\ell)$. In this way, the attention weight between positions $m$ and $n$ inherently contains relative positional information. 
% The $\text{Re}(\cdot)$ denotes taking the real part of the inner product. 

To integrate behavioral collaborative signals, we propose QRoPE that injects modulation factors derived from questions' ID embeddings using a behavioral modulation module (BMM)  into RoPE. We feed the combined ID embedding $\mathbf{e}_t = \mathbf{e}_{q_t} + \mathbf{e}_{r_t} \in \mathbf{R}^{d_e}$ into $\text{BMM}$, where $\mathbf{e}_{q_t}, \mathbf{e}_{r_t} \in \mathbf{R}^{d_e}$ are the learnable ID embeddings for question $q_t$ and response $r_t$ respectively, and $d_e$ is the embedding dimension. This module is implemented as a linear projection layer followed by a sigmoid activation function:
\begin{align}
  \boldsymbol{\alpha}_t = \text{BMM}(\mathbf{e}_t) \in (0,1)^{|L|/2}.
\end{align}
The dimension of $\boldsymbol{\alpha}_t$ is $|L|/2$, which matches the number of frequency pairs, allowing each modulation factor $\alpha_{t,\ell}$ to control the $\ell$-th frequency pair.
% Thus, we extend the standard RoPE formulation by introducing behavioral modulation factors $\boldsymbol{\alpha}_m, \boldsymbol{\alpha}_n \in (0,1)^{|L|/2}$ derived from ID embeddings $\mathbf{e}_m$ and $\mathbf{e}_n$ via the $\text{BMM}$, respectively.
% derived from ID embeddings $\mathbf{e}_m$ and $\mathbf{e}_n$
% via the $\text{BMM}$, respectively.
% Since RoPE divides the $|L|$-dimensional space into $|L|/2$ frequency pairs (as explained in the RoPE foundation), : $\boldsymbol{\alpha}_m = \text{BMM}(\mathbf{e}_m)$ and $\boldsymbol{\alpha}_n = \text{BMM}(\mathbf{e}_n)$, where $\mathbf{e}_m, \mathbf{e}_n \in \mathbf{R}^{d_e}$ are corresponding ID embeddings at timestamps $m$ and $n$.
We apply the $|L|/2$ modulation factors directly to the $|L|/2$ frequency pairs: each modulation factor $\alpha_{m,\ell}\in \boldsymbol{\alpha}_m$ scales the $\ell$-th frequency pair $(2\ell-1, 2\ell)$ after rotation.
Thus, our QRoPE extends the standard RoPE formulation by introducing behavioral modulation factors $\boldsymbol{\alpha}_m, \boldsymbol{\alpha}_n \in (0,1)^{|L|/2}$.
The attention weight between positions $m$ and $n$ is computed as:
\begin{align}
\text{Re}(\mathbf{z}_m^* \mathbf{W}_q^* \mathbf{W}_k \mathbf{z}_n(\boldsymbol{\alpha}_m \odot \boldsymbol{\alpha}_n) \mathbf{e}^{i \boldsymbol{\theta}(n-m)}),
\end{align}
% where $\odot$ denotes the Hadamard product. Thereby, our modulated QRoPE directly injects behavioral information learned from ID embeddings into the distribution of attention weights by scaling each frequency component through $\boldsymbol{\alpha}_m \odot \boldsymbol{\alpha}_n$, allowing the model to adaptively adjust attention patterns. 
% \begin{property}(Behavioral–Positional Decoupling)
% \label{prop:qrope_decoupling}
% QRoPE modulates the amplitude of each RoPE frequency component through behavioral ID embeddings, without interfering with the positional phase encoding.
% \end{property}
where $\odot$ denotes the Hadamard product. Thereby, our modulated QRoPE directly injects behavioral information learned from ID embeddings into the distribution of attention weights by scaling each frequency component through $\boldsymbol{\alpha}_m \odot \boldsymbol{\alpha}_n$, allowing the model to adaptively adjust attention patterns.
This design enjoys the following desirable property (formal analysis is given in Section~\ref{sec:theory}):
% Since QRoPE only rescales the amplitude of each RoPE frequency component while leaving the relative-position phase term unchanged, it injects collaborative signals without destroying RoPE's relative positional structure.
\begin{property}[Behavioral--Positional Decoupling]
\label{prop:qrope_decoupling}
QRoPE injects behavioral signals as amplitude modulation over RoPE frequency components while preserving the relative-position phase term.
\end{property}
% The proof of Property~\ref{prop:qrope_decoupling} is provided in Appendix~\ref{sec:theory_qrope}.
% \begin{property}[Behavioral–Positional Decoupling]
% \label{prop:qrope_decoupling}
% QRoPE modulates the amplitude of each RoPE frequency component through behavioral ID embeddings, without interfering with the function of positional phase encoding.
% \end{property}
\subsubsection{Overall Objectives}
Inputting the code embeddings $\{\mathbf{z}_i\}_{i=1}^{i=t}$, the attention-based KT backbone with QRoPE generates knowledge state $\mathbf{h}_t \in \mathbf{R}^{d_e}$, summarizing the student's cognitive levels after observing $(q_{i}, s_{i}, r_{i})^{i=t}_{i=1}$. For the next question $q_{t+1}$, we obtain its ID embedding $\mathbf{e}_{q_{t+1}} \in \mathbf{R}^{d_e}$ and concatenate it with the knowledge state. The final prediction is produced by a prediction head $\text{PredHead}(\cdot)$ implemented with a three-layer MLPs with Sigmoid activations~\cite{li2017convergence} and dropout:
\begin{align}
    \hat{r}_{t+1} = \text{PredHead}([\mathbf{h}_t ; \mathbf{e}_{q_{t+1}}]),
\end{align}
The primary training objective $\mathcal{L}_{BCE}$ is the binary cross-entropy (BCE) loss between these predictions and the ground-truth correctness labels over all timestamps:
\begin{align}
\mathcal{L}_{BCE}= -\frac{1}{|{T}|}\sum_{t=1}^{T} \big[r_t \log \hat{r}_t + (1-r_t)\log(1-\hat{r}_t)\big].
\end{align}
The overall optimization objective combines the primary prediction with DCW regularization:
\begin{align}
\mathcal{L} = \mathcal{L}_{BCE} + \lambda \mathcal{L}_{DCW},
\end{align}
where $\lambda$ controls regularization strength. 
% The interplay between these two objectives is crucial: $\mathcal{L}_{BCE}$ drives the model to capture predictive patterns, while the auxiliary term $\mathcal{L}_{DTW}$ regularizes the semantic representation geometry—enforcing consistency with code-evolution trajectories—so as to better support the primary prediction task. 

\subsection{Theoretical Analysis}
\label{sec:theory}
% We prove Properties~\ref{prop:semantic_sensitivity}--\ref{prop:qrope_decoupling}.

\begin{proof}[Proof of Property~\ref{prop:semantic_sensitivity}]
Let $s_{t-1} = (a_1,\dots,a_m)$ and $s_t = (b_1,\dots,b_n)$ be two consecutive code submissions with corresponding token embeddings $E_{s_{t-1}} = (\mathbf{e}^{t-1}_1,\dots,\mathbf{e}^{t-1}_m)$ and $E_{s_t} = (\mathbf{e}^t_1,\dots,\mathbf{e}^t_n)$. The local cost between tokens is $d(\mathbf{e}^{t-1}_i,\mathbf{e}^t_j) = 1 - \cos(\mathbf{e}^{t-1}_i,\mathbf{e}^t_j)$, and the DCW distance is defined as:
\begin{align}
    d_{\mathrm{DCW}}^{(t)} = \min_{\pi \in \Pi(m,n)} \sum_{(i,j)\in\pi} d(\mathbf{e}^{t-1}_i,\mathbf{e}^t_j),
\end{align}
where $\Pi(m,n)$ denotes the set of admissible warping paths satisfying standard DTW-style monotonicity and continuity constraints. Tokens are partitioned into semantic tokens and non-semantic tokens.

Let $J_{\mathrm{ins}} \subseteq \{1,\dots,n\}$ denote the index set of tokens in $s_t$ that are semantically novel with respect to $s_{t-1}$, and assume there exists a constant $\rho < 1$ such that
\begin{align}
    \cos(\mathbf{e}^{t-1}_i, \mathbf{e}^t_j) \le \rho \qquad \forall\, j \in J_{\mathrm{ins}},\ \forall\, i \in \{1,\dots,m\}.
\end{align}
Consider any admissible path $\pi \in \Pi(m,n)$. By the monotonicity and continuity constraints of the warping path, and since $\pi$ must begin near $(1,1)$ and end near $(m,n)$, it cannot skip an entire column $j$. Therefore, for every $j \in J_{\mathrm{ins}}$, the path must visit at least one grid point $(i,j)$ for some $i \in \{1,\dots,m\}$. At any such point, the assumption yields
\begin{align}
    d(\mathbf{e}^{t-1}_i, \mathbf{e}^t_j) = 1 - \cos(\mathbf{e}^{t-1}_i, \mathbf{e}^t_j) \ge 1 - \rho.
\end{align}

Summing over all points on $\pi$ and taking the minimum over all admissible paths,
\begin{align}
    d_{\mathrm{DCW}}^{(t)} = \min_{\pi \in \Pi(m,n)} \sum_{(i,j)\in\pi} d(\mathbf{e}^{t-1}_i, \mathbf{e}^t_j) \ge |J_{\mathrm{ins}}|(1-\rho) > 0.
\end{align}

The analogous bound for deleted semantically novel tokens follows by the symmetric argument, viewing the transition from $s_t$ back to $s_{t-1}$. This shows that inserting or removing semantically novel tokens increases $d_{\mathrm{DCW}}^{(t)}$ proportionally to both their number and semantic deviation, establishing Property~\ref{prop:semantic_sensitivity}.
\end{proof}

\begin{proof}[Proof of Property~\ref{prop:surface_robustness}]
Assume that semantics-irrelevant edits are confined to a local window of length at most $K$, that tokens outside the edited window are unchanged or have negligible matching cost, and that semantic tokens inside the edited window admit an order-preserving matching $\sigma : S_{t-1} \to S_t$ satisfying:
\begin{align}
    \cos(\mathbf{e}^{t-1}_i, \mathbf{e}^t_{\sigma(i)}) \ge 1 - \varepsilon \qquad \forall\, i \in S_{t-1},
\end{align}
that at most $K'$ non-semantic tokens are inserted or deleted, and that for each non-semantic token $u$ there exists a nearby token $v$ in its local context with $\cos(\mathbf{e}_u, \mathbf{e}_v) \ge 1-\varepsilon$. This assumption is consistent with pre-trained encoders (including Qwen3-Embedding-0.6B used in our framework)~\cite{yang2025qwen3}: contextual token embeddings at adjacent positions tend to exhibit high cosine similarity due to shared local context, so the traversal cost over non-semantic tokens is reasonably modeled by a small $\varepsilon$.

We construct an explicit low-cost path $\pi_0$ by aligning semantic tokens according to $\sigma$ and inserting unit steps to traverse non-semantic tokens. Since $\sigma$ is order-preserving, a monotone path visiting the matched positions $(i, \sigma(i))$ exists using only unit horizontal, vertical, and diagonal steps. At each matched pair, the similarity assumption gives:
\begin{align}
    d(\mathbf{e}^{t-1}_i, \mathbf{e}^t_{\sigma(i)}) = 1 - \cos(\mathbf{e}^{t-1}_i, \mathbf{e}^t_{\sigma(i)}) \le \varepsilon,
\end{align}
so the total cost over the affected semantic tokens is bounded by $\mathrm{cost}_{\mathrm{sem}} \le C_2 K\varepsilon$ for some constant $C_2 > 0$. For the at most $K'$ non-semantic insertions and deletions, each traversal step costs at most $O(\varepsilon)$ by the embedding assumption, giving $\mathrm{cost}_{\mathrm{non\text{-}sem}} \le C_1 K'\varepsilon$ for some constant $C_1 > 0$. Summing both contributions,
\begin{align}
    d_{\mathrm{DCW}}^{(t)} \le \sum_{(i,j)\in\pi_0} d(\mathbf{e}^{t-1}_i, \mathbf{e}^t_j) \le C_2 K\varepsilon + C_1 K'\varepsilon \le C(K+K')\varepsilon,
\end{align}
where $C = \max\{C_1, C_2\}$ depends only on local path geometry. Thus the DCW distance is of order $O((K+K')\varepsilon)$, remaining small whenever $K$, $K'$, and $\varepsilon$ are small, which proves Property~\ref{prop:surface_robustness}.
\end{proof}

\begin{proof}[Proof of Property~\ref{prop:qrope_decoupling}]
We derive the factorization by expanding the QRoPE attention weight from the underlying RoPE rotation structure. RoPE divides the $|L|$-dimensional embedding space into $|L|/2$ frequency pairs. For the $\ell$-th pair $(2\ell-1, 2\ell)$, applying rotations at positions $m$ and $n$ with frequency $\theta_\ell$ and then taking the inner product gives:
\begin{align}
\langle \mathbf{R}_\ell(m\theta_\ell)\mathbf{q}_\ell,\, \mathbf{R}_\ell(n\theta_\ell)\mathbf{k}_\ell \rangle
= \langle \mathbf{q}_\ell,\, \mathbf{R}_\ell((n-m)\theta_\ell)\mathbf{k}_\ell \rangle,
\end{align}
where the last equality follows from $\mathbf{R}_\ell(m\theta_\ell)^\top \mathbf{R}_\ell(n\theta_\ell) = \mathbf{R}_\ell((n-m)\theta_\ell)$, i.e., the rotation matrices cancel to leave only the relative angle $(n-m)\theta_\ell$. Representing each 2D pair as a complex number and summing over all $|L|/2$ frequency pairs yields the standard RoPE attention:
\begin{align}
A^{\mathrm{RoPE}}_{m,n} &= \mathrm{Re}(\mathbf{z}_m^* \mathbf{W}_q^* \mathbf{W}_k \mathbf{z}_n\, e^{i\boldsymbol{\theta}(n-m)})
\\&= \sum_{\ell=1}^{|L|/2} \mathrm{Re}\!\left([\mathbf{z}_m^* \mathbf{W}_q^* \mathbf{W}_k \mathbf{z}_n]_\ell \cdot e^{i\theta_\ell(n-m)}\right).\nonumber
\end{align}
QRoPE introduces behavioral modulation vectors $\boldsymbol{\alpha}_m = \mathrm{BMM}(\mathbf{e}_m) \in (0,1)^{|L|/2}$ and $\boldsymbol{\alpha}_n = \mathrm{BMM}(\mathbf{e}_n) \in (0,1)^{|L|/2}$, derived independently from the ID embeddings at positions $m$ and $n$ respectively, where $\alpha_{m,\ell}$ denotes the $\ell$-th element of $\boldsymbol{\alpha}_m$. Each $\alpha_{m,\ell}$ scales the $\ell$-th frequency component after rotation. Substituting $(\boldsymbol{\alpha}_m \odot \boldsymbol{\alpha}_n)$ into the attention formula:
\begin{align}
A_{m,n}
&= \mathrm{Re}\!\left(\mathbf{z}_m^* \mathbf{W}_q^* \mathbf{W}_k \mathbf{z}_n\,(\boldsymbol{\alpha}_m \odot \boldsymbol{\alpha}_n)\, e^{i\boldsymbol{\theta}(n-m)}\right) \nonumber\\
&= \sum_{\ell=1}^{|L|/2} \alpha_{m,\ell}\cdot\alpha_{n,\ell}\cdot \mathrm{Re}\!\left([\mathbf{z}_m^* \mathbf{W}_q^* \mathbf{W}_k \mathbf{z}_n]_\ell \cdot e^{i\theta_\ell(n-m)}\right) \nonumber\\
&= \sum_{\ell=1}^{|L|/2} \alpha_{m,\ell}\cdot\alpha_{n,\ell}\cdot A^{\mathrm{RoPE}}_{m,n,\ell}.
\end{align}
This establishes the per-frequency factorization $A_{m,n,\ell} = \alpha_{m,\ell}\cdot\alpha_{n,\ell}\cdot A^{\mathrm{RoPE}}_{m,n,\ell}$. Consequently, the attention logit $A_{m,n}$ remains an explicit function of the relative offset $(n-m)$ through the phase factors in each $A^{\mathrm{RoPE}}_{m,n,\ell}$, whereas behavioral ID embeddings affect only the real-valued amplitudes $\alpha_{m,\ell}\alpha_{n,\ell}$. Normalized attention weights follow by softmax and thus inherit this $(n-m)$ dependence in the resulting attention pattern, establishing Property~\ref{prop:qrope_decoupling}.
\end{proof}

\section{Experiments}
We conduct comprehensive experiments to address the following questions: \textbf{RQ1:} Can Code$\times$KT enhance the performance of implemented KT backbones compared to state-of-the-art baselines? \textbf{RQ2:} How do the various components designed in Code$\times$KT influence its performance? \textbf{RQ3:}  How sensitive is Code$\times$KT to key hyperparameters (top-$k$ and $\lambda$)? \textbf{RQ4:} Can Code$\times$KT effectively identify semantically salient code tokens, and does the Question-Aware RoPE mechanism capture long-term dependencies?
% \begin{itemize}
%     \item \textbf{RQ1:} Can Code$\times$KT enhance the performance of implemented KT backbones compared to state-of-the-art baselines?
%     \item \textbf{RQ2:} How do the various components designed in Code$\times$KT influence its performance?
%     \item \textbf{RQ3:}  How sensitive is Code$\times$KT to key hyperparameters (top-$k$ and $\lambda$)?
%     \item \textbf{RQ4:} Can Code$\times$KT effectively identify semantically salient code tokens, and does the Question-Aware RoPE mechanism capture long-term dependencies?
% \end{itemize}

% \textbf{RQ4:} Can Code$\times$KT effectively identify semantically salient code tokens, and does the Question-Aware RoPE mechanism capture long-term dependencies?

\begin{table}[!b]
\centering
\caption{Statistics of the preprocessed datasets.}
\resizebox{0.9\linewidth}{!}{
\begin{tabular}{lcccc}
\hline\hline
\textbf{Datasets} & \textbf{C++} & \textbf{Python} & \textbf{Java} & \textbf{C} \\
\hline
\# Questions & 4,005 & 2,532 & 3,029 & 3,017 \\
% \# Records & 50,000 & 50,000 & 50,000 & 50,000 \\
\# Students & 1,000 & 1,000 & 1,000 & 1,000 \\
\# Records & 161,394 & 313,430 & 138,881 & 127,684 \\
% \# Med Length & 173 & 57 & 114 & 72 \\
\# Avg. Changes &  12.8 &  7.2 &  9.7 & 5.9 \\
\hline
\hline
\end{tabular}}
\label{tab:dataset_stats}
\end{table}

\begin{table*}[!htbp]
\centering
\normalsize
\caption{Performance comparison of different models on four programming languages. The best performances for each metric are denoted in bold, and the second is underlined. For AUC and ACC, higher values are better (↑), while for RMSE, lower values are better (↓). The "*" denotes the model without finetuning.}
\resizebox{0.9\textwidth}{!}{
\begin{tabular}{ c|ccc |ccc| ccc |ccc}
\hline\hline
\multirow{2}{*}{\textbf{Datasets}}& \multicolumn{3}{c |}{\textbf{C++}}  & \multicolumn{3}{c |}{\textbf{Java}} & \multicolumn{3}{c |}{\textbf{C}} & \multicolumn{3}{c }{\textbf{Python}} \\ 
\cline{2-13}
  & \textbf{AUC}$\uparrow$ & \textbf{ACC}$\uparrow$ &\textbf{RMSE}$\downarrow$ & \textbf{AUC}$\uparrow$ & \textbf{ACC}$\uparrow$ &\textbf{RMSE}$\downarrow$  & \textbf{AUC}$\uparrow$ & \textbf{ACC}$\uparrow$ &\textbf{RMSE}$\downarrow$  & \textbf{AUC}$\uparrow$ & \textbf{ACC}$\uparrow$ &\textbf{RMSE}$\downarrow$   \\ \hline
\multicolumn{13}{c}{\textbf{Conventional KT models}} \\
\hline
DKT & 71.82 & 68.52 & 45.53 & 71.58 & 66.05 & 46.58 & 69.83 & 64.78 & 47.32 & 76.87 & 70.30 & 43.96 \\

AKT & 76.71 & 70.51 & 43.49 & 74.69 & 68.57 & 45.67 & 74.46 & 69.39 & 44.90 & 78.15 & 71.94 & 43.47 \\

FolibiKT & 76.83 & 70.71 & 43.25 & 75.79 & 69.34 & 44.92 & 75.12 & 69.61 & 45.47 & 78.22 & 71.76 & 43.46 \\

SparseKT & 75.98 & 70.49 & 43.84 & 75.11 & 68.84 & 45.09 & 74.69 & 69.05 & 45.04 & 77.33 & 70.66 & 43.80 \\

DisKT & 77.67 & 71.56 & 43.85 & 76.57 & 69.20 & 44.74 & 75.92 & 68.74 & 45.01 & 78.77 & 72.06 & 43.21 \\
\hline
\multicolumn{13}{c}{\textbf{PKT models}} \\
\hline
OKT & 75.42 & 69.60 & 44.62 & 74.77 & 68.74 & 45.11 & 75.45 & 69.66 & 44.62 & 77.93 & 70.85 & 43.58 \\

Help-DKT & 77.15 & 71.92 & 43.07 & 76.13 & 69.82 & 44.58 & 73.72 & 68.14 & 45.32 & 78.93 & 71.36 & 43.13 \\

Agent4Edu* & 73.57 & 69.31 & 44.65 & 69.66 & 64.47 & 47.34 & 65.71 & 60.78 & 47.55 & 71.81 & 64.77 & 47.81 \\

CoderAgent* & 72.03 & 67.11 & 45.74 & 70.23 & 65.74 & 46.13 & 66.06 & 61.87 & 48.29 & 74.99 & 68.44 & 44.85 \\

CEKT & 77.82 & 71.81 & 42.80 & 77.17 & 70.51 & 44.54 & 76.21 & 70.42 & 44.12 & 79.08 & 72.12 & 42.94 \\

% Coda & 78.33 & 72.29 & 42.66 & 77.42 & 70.45 & 43.98 & 77.18 & 71.49 & 43.79 & 80.12 & 72.66 & 42.53 \\
Coda & 77.95 & 71.90 & 42.74 & 77.22 & 70.45 & 43.98 & 77.18 & 71.49 & 43.79 & 79.88 & 72.58 & 42.53 \\
\hline
\multicolumn{13}{c}{\textbf{Code$\times$KT (Ours)}} \\
\hline
% \rowcolor{cyan!10} 
CodeAKT & 78.20 & 72.16 & 42.79 & 77.87 & 71.47 & 43.69 & 78.23 & 71.93 & 43.31 & 79.62 & 72.67 & 42.64 \\

% CodeFolibiKT & \underline{78.79} & 72.49 & \underline{42.57} & \textbf{78.68} & \underline{71.79} & \textbf{43.35} & 78.01 & 71.63 & 43.90 & \textbf{81.36} & \textbf{74.09} & \textbf{41.80} \\

CodeFolibiKT & \underline{78.79} & 72.49 & \underline{42.57} & \textbf{78.75} & \underline{71.79} & \textbf{43.35} & 78.01 & 71.63 & 43.90 & \textbf{81.55} & \textbf{74.09} & \textbf{41.80} \\

CodeSparseKT & 78.51 & \underline{72.56} & 42.64 & 77.93 & 70.38 & 44.28 & \underline{78.40} & \textbf{72.20} & \underline{43.15} & \underline{81.16} & \underline{73.36} & \underline{41.92} \\

CodeDisKT & \textbf{79.82} & \textbf{73.35} & \textbf{41.85} & \underline{78.66} & \textbf{72.01} & \underline{43.61} & \textbf{79.46} & \underline{72.08} & \textbf{43.09} & 80.53 & 73.25 & 42.71 \\
% \rowcolor{cyan!10} 
% \textbf{\% Improve} & - & - & - & - & - & - & - & - & - & - & - & - \\

\hline\hline
\end{tabular}
}
\label{tab:comparison}
\end{table*}

\subsection{Datasets and Baselines}
% We evaluate Code$\times$KT on four representative programming languages from IBM Project CodeNet~\footnote{\url{https://github.com/IBM/Project_CodeNet}}: Python, Java, C, and C++. 
% ~\footnote{\url{https://github.com/IBM/Project_CodeNet}}
We evaluate Code$\times$KT on IBM Project CodeNet. The dataset contains over 14 million code submissions across 50+ programming languages, including practice records from users of varying expertise levels. 
% The problem sets cover a wide array of topics, from simple exercises to advanced algorithms.
% In this study, we focus on four representative programming languages: Python, Java, C, and C++. 
Compared with prior PKT studies that are often evaluated on a single programming language~\cite{liu2022open,liang2022help} or limited language settings~\cite{coderagent2024,gao2025denoising}, our experiments cover four mainstream programming languages: C++, Python, Java, and C.
In online programming data, a single student may submit code for the same exercise multiple times. 
% To more accurately assess students' programming skills and capture the iterative refinement process, 
We retain all submission attempts rather than only the first submission, as the evolution trajectory between consecutive attempts provides crucial signals. Table~\ref{tab:dataset_stats} presents detailed statistical information on the preprocessed datasets. The table reports several key metrics: \textbf{\# Students} denotes the number of students; \textbf{\# Questions} represents the total number of distinct programming questions; \textbf{\# Records} indicates the total number of submission records; and \textbf{\# Avg. Changes} represents the average code modifications between consecutive submissions for the same questions. 

For baselines, we implement our framework Code$\times$KT on four attention-based KT models: AKT~\cite{akt}, FolibiKT~\cite{folibikt}, SparseKT~\cite{sparse-kt}, and DisKT~\cite{zhou2025disentangled}, and compare them against 5 KT baselines (DKT~\cite{dkt}, AKT, FolibiKT, SparseKT, and DisKT) and 6 PKT baselines (OKT~\cite{liu2022open}, Help-DKT~\cite{liang2022help}, Agent4Edu~\cite{agent4edu2024}, CoderAgent~\cite{coderagent2024}, CEKT~\cite{sun2025harnessing}, and Coda~\cite{gao2025denoising}).

\subsection{Implementation Details}
All experiments are conducted on a server equipped with 8 NVIDIA A100-SXM4-80GB GPUs using mixed precision training. All models are trained using 5-fold cross-validation with the Adam optimizer~\cite{kingma2014adam}. We split the data at the student level, ensuring that the interaction sequences of the same student never appear in both training and test folds. 10\% of the training set is used for validation, which is not only used for parameter tuning but also for early stopping strategy (if AUC does not improve within 10 epochs). For code representation, we employ Qwen3-Embedding-0.6B~\cite{yang2025qwen3} as the frozen LLM-EMB to encode textual code submissions, which balances semantic capability with computational efficiency. More detailed implementation configurations and hyperparameter settings are provided in our anonymous code repository.

\subsection{Comparison Studies (RQ1)}
Table~\ref{tab:comparison} presents the performance comparison across four datasets. Several key insights emerge from the results.
First,  some KT models achieve competitive results solely through ID embeddings. For instance, DisKT achieves an AUC of 78.77 on the Python dataset, which is comparable to or even better than some early PKT models. This suggests that ID information contains substantial value, as it allows models to leverage latent collaborative signals.
Second, among the PKT baselines, CEKT generally exhibits strong performance. CEKT leverages LLMs to mine explicit knowledge point associations from textual descriptions while simultaneously utilizing ID information for modeling.
 % Coda's superior results (e.g., 80.12 AUC on Python) highlight the importance of "delta" information in submission trajectories, where iterative refinement serves as a fine-grained signal of cognitive evolution.
Besides, Coda achieves impressive results (e.g., 79.88 AUC on Python) by focusing on refining students' code content.
% It employs contrastive learning to constrain the semantic consistency between consecutive submissions, highlights that the "delta" information can provides crucial fine-grained signals. 
It constructs code graphs to identify unwanted noise (e.g. task-irrelevant snippet) for enhancing the discriminability of code embeddings, highlights the importance of capturing the key information.
Finally, our Code$\times$KT framework consistently enhances all implemented attention-based KT models, yielding AUC improvements of 1.47\% to 3.83\%. These boosted models achieve new state-of-the-art results across all datasets, outperforming the best baseline by 1.48\%--2.28\% in absolute AUC.
\begin{figure}[!t]
    \centering
    \includegraphics[width=1\linewidth]{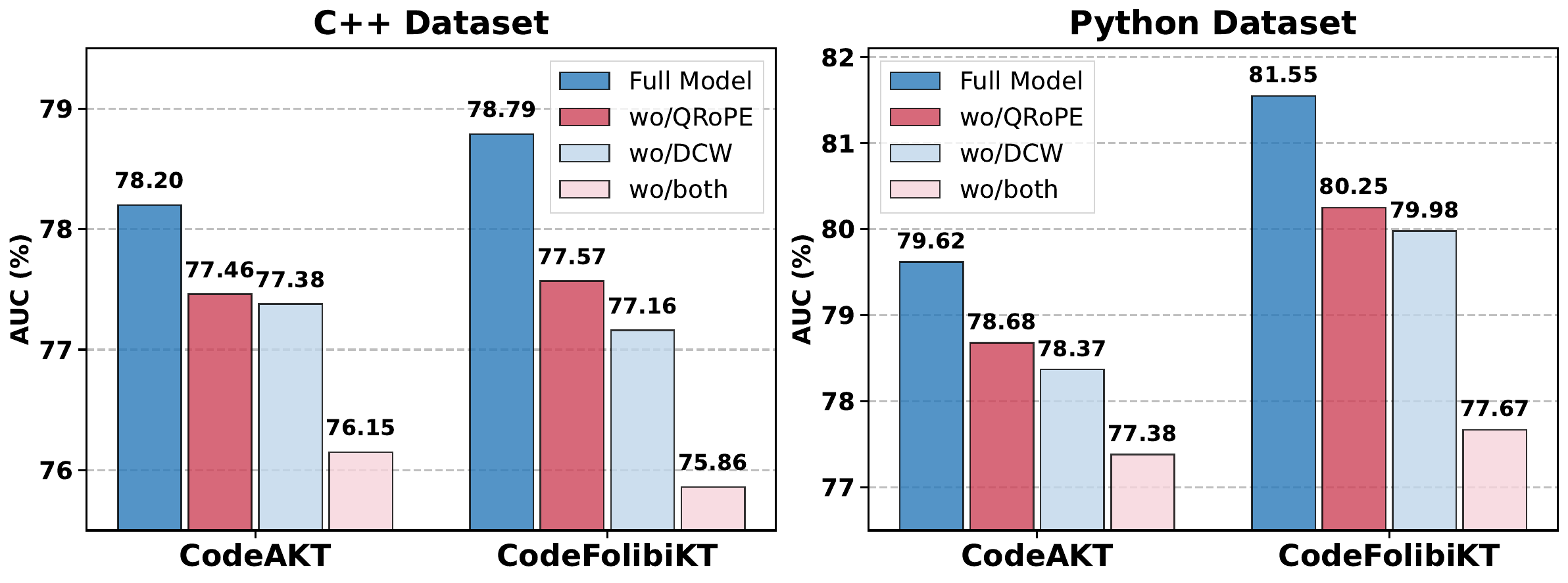}
    \Description{Bar charts comparing ablation variants of CodeAKT and CodeFolibiKT on C++ and Python datasets, showing how removing each component changes AUC and ACC.}
    \caption{Ablation studies on C++ and Python datasets using implemented CodeAKT and CodeFolibiKT. 
    }
    \label{fig:ablation}
\end{figure}

\subsection{Ablation Studies (RQ2 \& RQ3)}
\subsubsection{Effectiveness of Components (RQ2)}
\label{sec:appendix_fusion}

To evaluate the contributions of each component in Code$\times$KT, we conduct ablation studies on C++ and Python. We compare each full model against three variants: (1) \text{wo/QRoPE}: removing the QRoPE mechanism; (2) \text{wo/DCW}: removing the DCW-based regularization loss; and (3) \text{wo/both}: removing both of the above components.
As shown in Figure~\ref{fig:ablation}, several observations can be made. First, the full model consistently outperforms all ablation variants, which validates that both semantic regularization and collaborative signals are indispensable for improving performance. Second, \text{wo/DCW} generally leads to a more significant performance drop compared to \text{wo/QRoPE}. For instance, on the Python dataset with CodeAKT, \text{wo/DCW} drops AUC by 1.25\%, compared to 0.94\% of \text{wo/QRoPE}. This suggests that explicitly capturing the fine-grained "delta" information in code evolution is the most critical factor in improving PKT accuracy.
Finally, \text{wo/both} performs the worst, highlighting the synergistic effect of our proposed components. 

\begin{table}[!t]
\centering
\small
\caption{Comparison of fusion strategies on CodeAKT.}
\resizebox{0.9\linewidth}{!}{
\begin{tabular}{c|cc|cc|cc}
\hline\hline
\multirow{2}{*}{\textbf{Strategies}} & \multicolumn{2}{c|}{\textbf{C++}} & \multicolumn{2}{c|}{\textbf{Python}} & \multicolumn{2}{c}{\textbf{Avg. Drop $\downarrow$}} \\ \cline{2-7} 
 & \textbf{AUC} & \textbf{ACC} & \textbf{AUC} & \textbf{ACC} & \textbf{AUC} & \textbf{ACC} \\ \hline
Add & 76.87 & 70.89 & 78.13 & 71.41 & -1.41 & -1.25 \\
Concat & 77.46 & 71.42 & 78.68 & 71.74 & -0.84 & -0.82 \\
Gate & 77.32 & 71.03 & 78.76 & 71.91 & -0.87 & -0.93 \\ \hline
\textbf{Our} & \textbf{78.20} & \textbf{72.12} & \textbf{79.62} & \textbf{72.67} & 0.00 & 0.00 \\ \hline\hline
\end{tabular}}
\label{tab:fusion_codeakt}
\end{table}

\begin{table}[!t]
\centering
\small
\caption{Comparison of fusion strategies on CodeFolibiKT.}
\resizebox{0.9\linewidth}{!}{
\begin{tabular}{c|cc|cc|cc}
\hline\hline
\multirow{2}{*}{\textbf{Strategies}} & \multicolumn{2}{c|}{\textbf{C++}} & \multicolumn{2}{c|}{\textbf{Python}} & \multicolumn{2}{c}{\textbf{Avg. Drop $\downarrow$}} \\ \cline{2-7} 
 & \textbf{AUC} & \textbf{ACC} & \textbf{AUC} & \textbf{ACC} & \textbf{AUC} & \textbf{ACC} \\ \hline
Add & 76.96 & 70.85 & 79.46 & 72.34 & -1.96 & -1.70 \\
Concat & 77.57 & 71.89 & 80.25 & 72.86 & -1.26 & -0.92 \\
Gate & 77.67 & 72.11 & 80.40 & 73.12 & -1.14 & -0.68 \\ \hline
\textbf{Our} & \textbf{78.79} & \textbf{72.49} & \textbf{81.55} & \textbf{74.09} & 0.00 & 0.00 \\ \hline\hline
\end{tabular}}
\label{tab:fusion_codefolibikt}
\end{table}

Furthermore, we provide a detailed comparative analysis of our QRoPE modulation mechanism against three widely-used information fusion strategies commonly used: \textbf{Add}: First, a multi-layer MLP adapter projects the code embedding $\mathbf{z}_{t}$ from dimension $d_s$ to $d_e$. Then, the ID embeddings and code semantic embeddings are summed: $\mathbf{z}_{t} = \mathbf{e}_{t} + \text{Adapter}(\mathbf{z}_{t})$, where $\text{Adapter}(\cdot)$ denotes the dimension reduction operation; \textbf{Concat}: First, a multi-layer MLP adapter projects the code embedding $\mathbf{z}_{t}$ from dimension $d_s$ to $d_e$. Then, the two modalities are concatenated and projected back to dimension $d_e$: $\mathbf{z}_{t} = \text{MLP}([\mathbf{e}_{t}; \text{Adapter}(\mathbf{z}_{t})])$, where $\text{Adapter}(\cdot)$ denotes the dimension reduction operation; \textbf{Gate}: A dynamic gating mechanism~\cite{jiao2024comprehensive} is employed to control the information flow from each modality: $\mathbf{z}_{t} = g \cdot \text{MLP}(\mathbf{e}_{t}) + (1-g) \cdot \text{MLP}(\mathbf{z}_{t})$, where $g = \sigma(\text{MLPs}([\mathbf{e}_{t}; \mathbf{z}_{t}]))$ is the learnable gate.

In all settings, the {DCW-based regularization loss} is applied to maintain semantic trajectory constraints for compressed code embeddings. Then, we observe how different fusion strategies between code embeddings and ID embeddings influence the predictive performance. Table~\ref{tab:fusion_codeakt} and Table~\ref{tab:fusion_codefolibikt} present the performance of these strategies using CodeAKT and CodeFolibiKT backbones, respectively. 
Among the baselines, the \textbf{Add} strategy consistently performs the worst, as simple summation fails to handle the significant semantic gap between ID and code modalities. In contrast, \textbf{Concat} and \textbf{Gate} achieve better results by introducing learnable projection layers or adaptive selection mechanisms to mitigate feature dominance. 
Importantly, our QRoPE consistently outperforms all compared fusion strategies by achieving a deeper, structural integration of collaborative and semantic features within the attention mechanism, thereby bypassing the complex embedding space alignment between different modalities.

\subsubsection{Hyperparameter Sensitivity (RQ3)}
%1231

\begin{figure}[!t]
    \centering
    \includegraphics[width=1\linewidth]{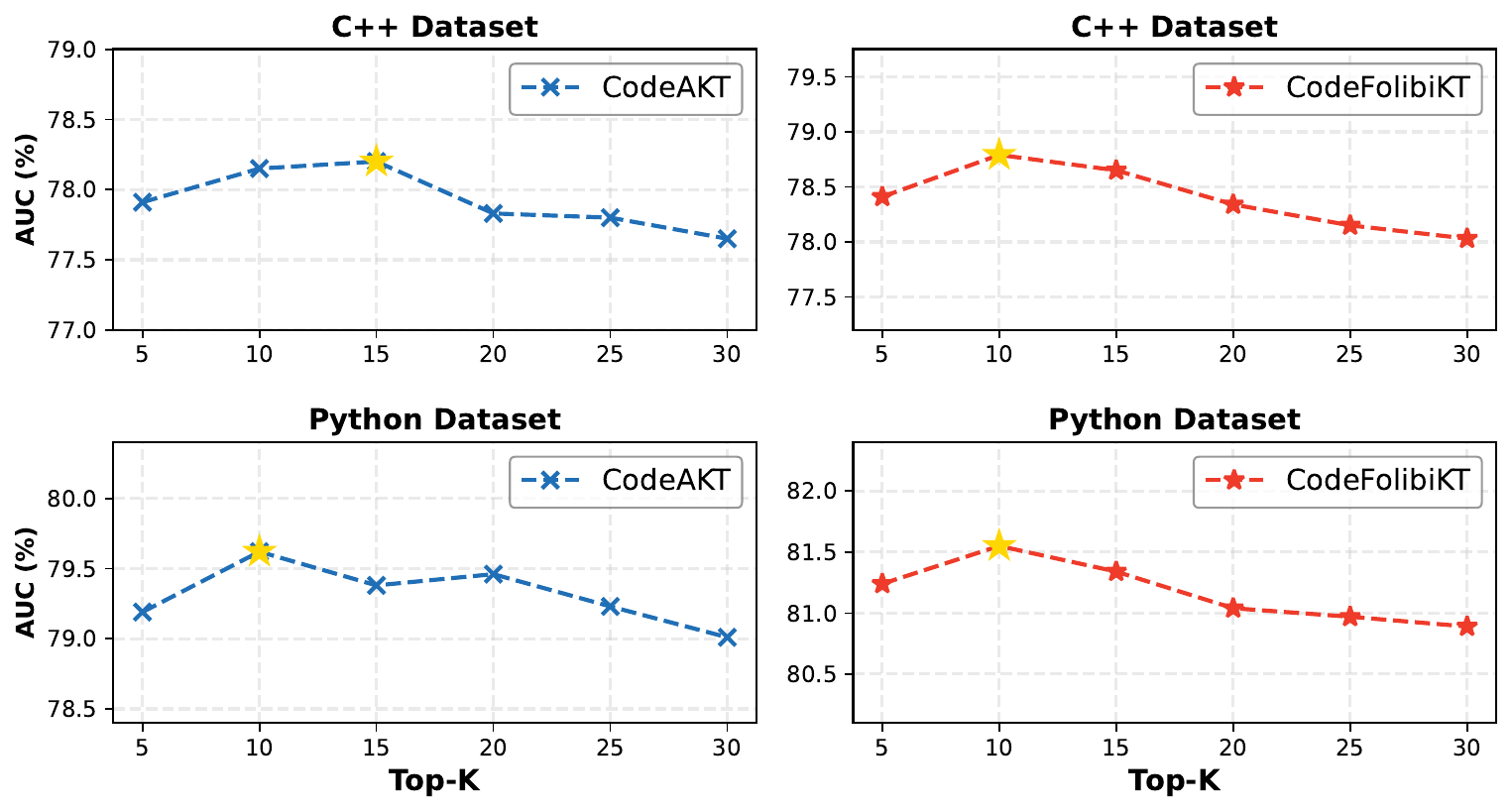}
    \Description{Line plots of AUC and ACC versus the number of selected tokens k on C++ and Python, with yellow stars marking the peak settings.}
    \caption{Sensitivity analysis of selected token $k$. Peak performances are highlighted with yellow stars.}
    \label{fig:topk_sensitivity}
\end{figure}
\begin{table}[!t]
\centering
\small
\caption{Sensitivity analysis of regularization strength $\lambda$ on CodeAKT ($\mathcal{M}_1$) and CodeFolibiKT ($\mathcal{M}_2$).}
\resizebox{0.95\linewidth}{!}{
\begin{tabular}{c|c|cc|cc|cc}
\hline\hline
\multirow{2}{*}{\textbf{Model}} & \multirow{2}{*}{$\lambda$} & \multicolumn{2}{c|}{\textbf{C++}} & \multicolumn{2}{c|}{\textbf{Python}} & \multicolumn{2}{c}{\textbf{Avg. Impv $\uparrow$}} \\ \cline{3-8}
 & & \textbf{AUC} & \textbf{ACC} & \textbf{AUC} & \textbf{ACC} & \textbf{AUC} & \textbf{ACC} \\ \hline
\multirow{7}{*}{$\mathcal{M}_1$} & 0 & 77.38 & 71.72 & 78.37 & 71.74 & 0.00 & 0.00 \\
 & 0.01 & 77.52 & 71.67 & 78.58 & 72.13 & +0.18 & +0.17 \\
 & 0.1 & 77.75 & 71.98 & 79.08 & 72.27 & +0.54 & +0.40 \\
 & 1.0 & \cellcolor{gray!20}\textbf{78.20} & \cellcolor{gray!20}\textbf{72.16} & 79.45 & 72.53 & \cellcolor{gray!20}\textbf{+0.95} & +0.62 \\
 & 4.0 & 78.01 & 72.04 & \cellcolor{gray!20}\textbf{79.62} & \cellcolor{gray!20}\textbf{72.67} & +0.94 & \cellcolor{gray!20}\textbf{+0.63} \\
 & 16.0 & 77.71 & 71.94 & 78.83 & 72.48 & +0.40 & +0.48 \\
 & 32.0 & 77.63 & 71.75 & 78.45 & 71.93 & +0.17 & +0.11 \\ \hline
\multirow{7}{*}{$\mathcal{M}_2$} & 0 & 77.16 & 71.39 & 79.98 & 72.41 & 0.00 & 0.00 \\
 & 0.01 & 77.40 & 71.78 & 80.42 & 73.04 & +0.34 & +0.51 \\
 & 0.1 & 77.81 & 72.08 & 80.98 & 73.42 & +0.83 & +0.85 \\
 & 1.0 & 78.51 & 72.36 & 81.15 & 73.53 & +1.26 & +1.05 \\
 & 4.0 & \cellcolor{gray!20}\textbf{78.79} & \cellcolor{gray!20}\textbf{72.49} & \cellcolor{gray!20}\textbf{81.55} & \cellcolor{gray!20}\textbf{74.19} & \cellcolor{gray!20}\textbf{+1.60} & \cellcolor{gray!20}\textbf{+1.44} \\
 & 16.0 & 78.30 & 72.44 & 81.20 & 73.68 & +1.18 & +1.16 \\
 & 32.0 & 77.66 & 72.14 & 80.87 & 73.59 & +0.70 & +0.97 \\ \hline\hline
\end{tabular}}
\label{tab:lambda_sensitivity}
\end{table}

%1230
We first investigate the impact of the hyperparameter $k$, which controls how many semantically salient tokens are selected in the TRM.
We conduct experiments using CodeAKT and CodeFolibiKT on both C++ and Python datasets, with $k$ varying from 5 to 30. 
As illustrated in Figure~\ref{fig:topk_sensitivity}, the AUC performance across all settings mainly exhibits a consistent "increase-then-decrease" trend.
For CodeFolibiKT, the optimal performance is consistently achieved at $k=10$ on both datasets.
For CodeAKT, the peak performance is reached at $k=15$ on the C++ dataset and $k=10$ on the Python dataset.
This trend suggests that while increasing $k$ initially allows the model to capture more semantic details, introducing excessive tokens leads to performance degradation.
The primary reason may be that a large $k$ tends to include redundant syntactic noise (e.g., brackets, common keywords) which dilutes the critical algorithmic signals.
Such sparsity of key information makes it more challenging to accurately capture students' cognitive levels.
% In summary, Code$\times$KT exhibits high robustness to the hyperparameter $k$, with the optimal values ($k \in [10, 15]$) closely aligning with the average code modification intensity observed across our datasets (e.g., average 12.8 for C++ and 14.2 for Python, as shown in Table~\ref{tab:dataset_stats}). 
In summary, CodeAKT and CodeFolibiKT exhibit high robustness to the hyperparameter $k$ within a reasonable range (e.g., $k \in [5, 20]$), with the optimal values ($k \in [10, 15]$) closely aligning with the observed average code modification intensity (e.g., average 12.8 for C++ and 7.2 for Python, shown in Table~\ref{tab:dataset_stats}).

Furthermore, we investigate the impact of the regularization strength $\lambda$ for our DCW-based regularization loss.
As shown in Table~\ref{tab:lambda_sensitivity}, the introduction of the $\mathcal{L}_{DCW}$ consistently yields performance gains across both backbones compared to the $\lambda=0$, which underscores the effectiveness of capturing meaningful semantic evolution for code embeddings.
Specifically, as $\lambda$ increases, the performance of both models initially improves and reaches its peak at optimal values—$\lambda=1.0$ or $4.0$ for CodeAKT and $\lambda=4.0$ for CodeFolibiKT—achieving average improvements of +0.95\% and +1.60\% in AUC, respectively.
However, as $\lambda$ continues to increase beyond these optimal points, a gradual decline in performance is observed.
% This suggests that while semantic trajectory constraints are beneficial, an excessively large $\lambda$ may over-regularize the embedding space, thereby interfering with the primary performance prediction objective.
This suggests that an appropriate $\lambda$ is crucial to balance the primary prediction objective with semantic trajectory constraints while maintaining sufficient gradient information for joint learning.

\subsection{Visualization Studies (RQ4)}

\begin{figure}[!t]
    \centering
    \includegraphics[width=\linewidth]{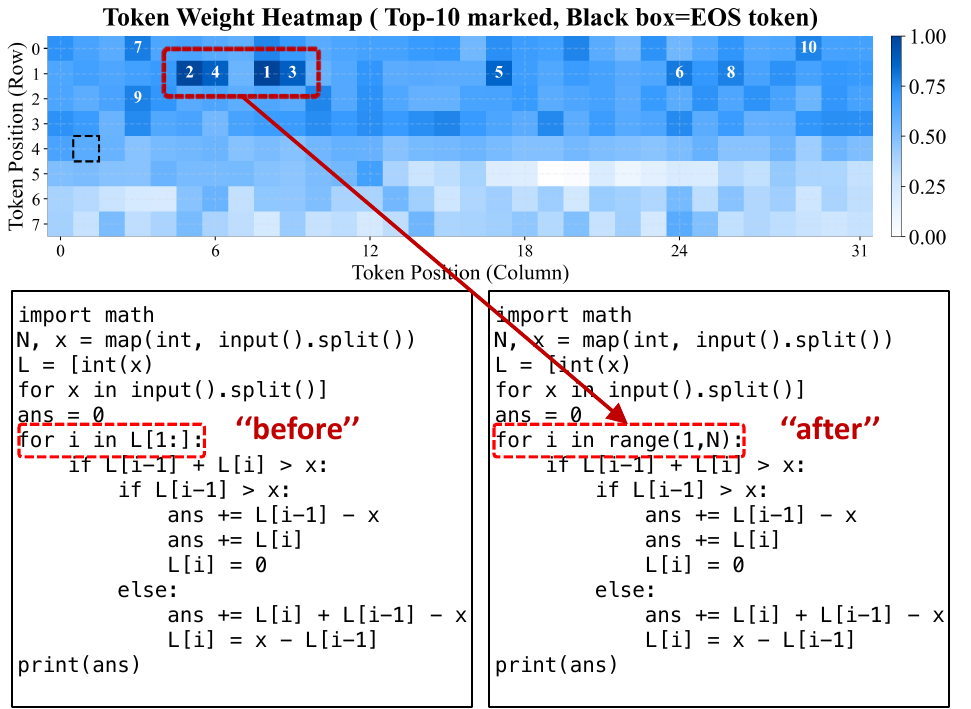}
    \Description{Two code snippets from consecutive submissions with tokens highlighted by learned importance weights, showing that the reweighting module emphasizes semantically changed tokens.}
    \caption{Visualization of token weights for adjacent submissions. }
    \label{fig:tokenweight}
\end{figure}

To verify whether the TRM effectively captures key refinements under the guidance of our regularization loss $\mathcal{L}_{DCW}$, we conduct a visualization analysis of token weights from adjacent code submissions.
Specifically, we reshape the sequence of 256 token weights outputted by TRM in CodeFolibiKT into a $32 \times 8$ matrix and display its weights as a heatmap, where the top-10 tokens are marked. 
As illustrated in Figure~\ref{fig:tokenweight}, the regions with significantly elevated weights are highly aligned with the code fragments where semantic modifications occur between the "before" and "after" snippets.
% The "before" and "after" snippets highlight a modification that aligns with the high-weight region in the heatmap.
This observation demonstrates that our module can adaptively assign higher importance to key tokens that reflect code evolution, thereby effectively characterizing the fine-grained "delta" information between consecutive submissions.
This provides more key semantic signals for subsequent trajectory modeling and student knowledge state estimation.
% Additionally, we investigate attention distribution patterns to verify the effectiveness of our QRoPE modulation mechanism(see Appendix~\ref{sec:appendix_case_studies}).

\begin{figure}[!t]
    \centering
    % 子图1
    \begin{subfigure}[b]{0.5\textwidth} % [b]：底部对齐，宽度为页面45%
        \centering
        \includegraphics[width=\linewidth]{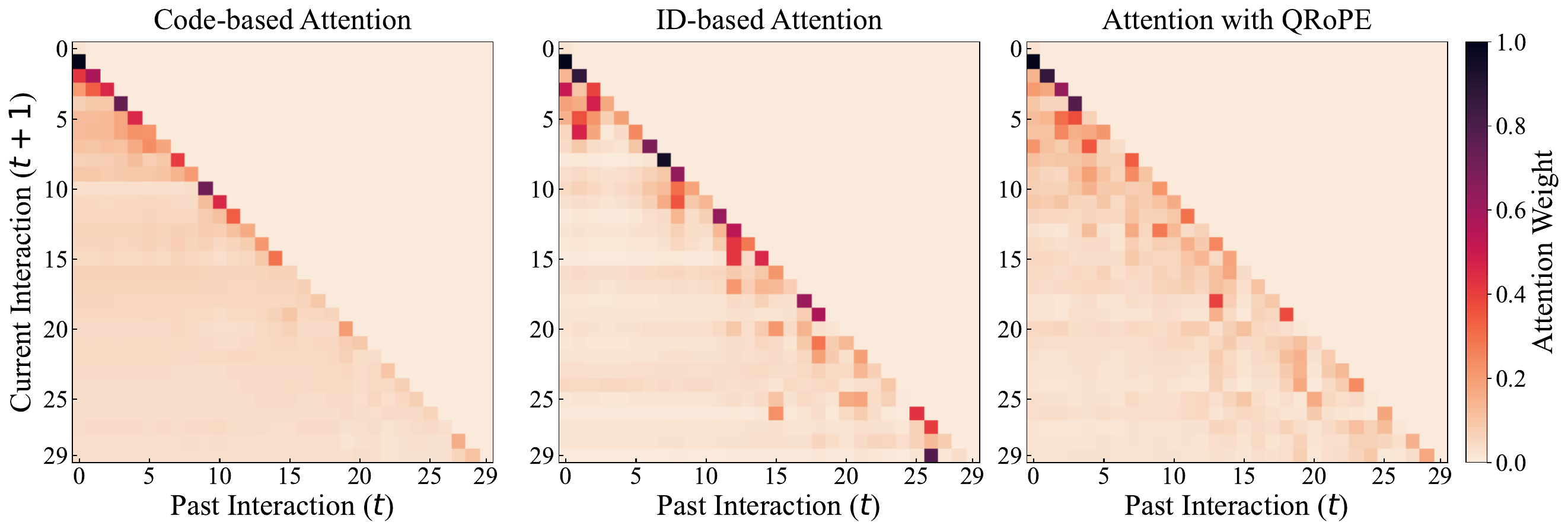}
        \Description{Three attention heatmaps for CodeAKT: code-based attention, ID-based attention, and attention with QRoPE.}
        \caption{CodeAKT}
        \label{subfig:sub1}
    \end{subfigure}
    \hfill % 子图之间的空白
    % 子图2
    \begin{subfigure}[b]{0.5\textwidth}
        \centering
        \includegraphics[width=\linewidth]{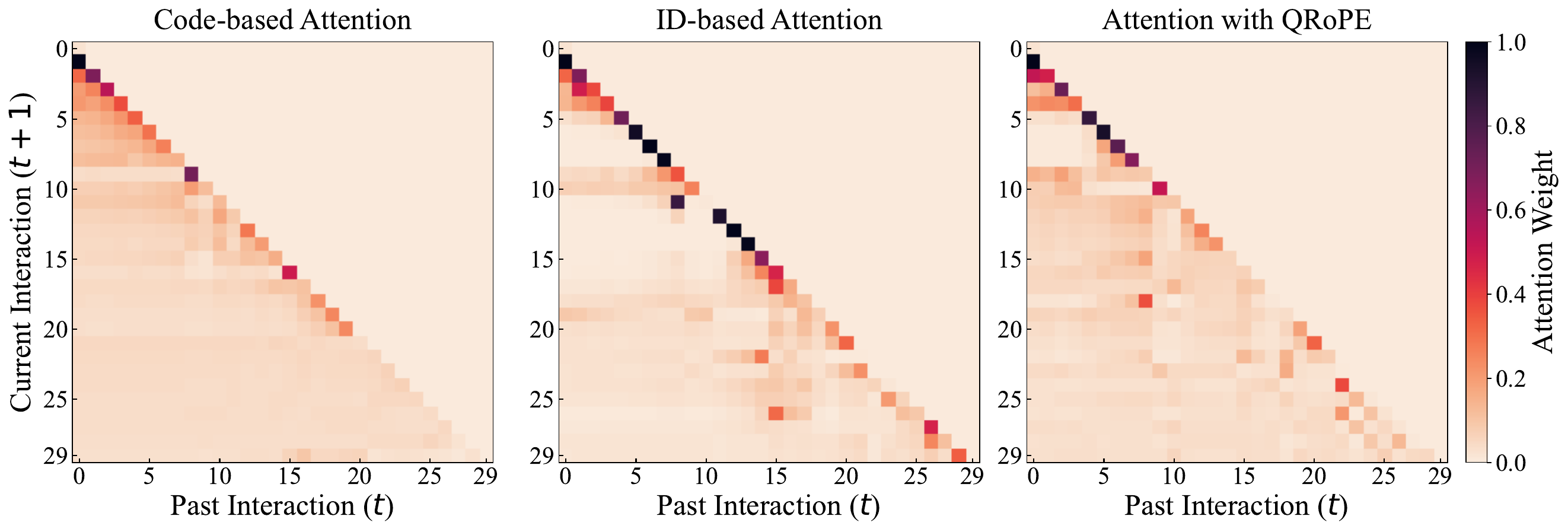}
        \Description{Three attention heatmaps for CodeFolibiKT: code-based attention, ID-based attention, and attention with QRoPE.}
        \caption{CodeFolibiKT}
        \label{subfig:sub2}
    \end{subfigure}
    % 总标题（整体编号，如Figure 1）
    \caption{Visualization of attention weights across different implementations. }
    \label{fig:main}
\end{figure}

Additionally, we investigate attention distribution patterns to verify the effectiveness of our QRoPE, which demonstrates how our framework refines the attention distribution for superior temporal modeling.
% Furthermore, we investigate attention distribution patterns to understand our QRoPE modulation mechanism. 
As illustrated in Figure~\ref{fig:main}, we compare three situations:
(1) \textbf{Code-based Attention}, which corresponds to our Code$\times$KT framework without QRoPE;
(2) \textbf{ID-based Attention}, which represents the standard 
attention mechanism in existing KT models;
and (3) \textbf{Attention with QRoPE}, which is our full Code$\times$KT model. Distinct behaviors emerge across the three implementations.
\textbf{Code-based Attention} (without QRoPE) exhibits smooth diagonal decay, capturing local semantics but failing to bridge long-term dependencies.
\textbf{ID-based Attention} can access more historical interactions compared to code-based attention, but remains concentrated near the diagonal due to the inherent distance decay mechanism in conventional attention-based KT models. This constraint limits its receptive field and hinders the effective utilization of long-term yet relevant history.
In contrast, our {QRoPE mechanism} dynamically adjusts attention frequencies through ID-driven modulation. This allows Code$\times$KT to maintain local focus while successfully identifying selective off-diagonal hotspots for distant, semantically relevant interactions, effectively integrating code semantics with collaborative behavioral patterns for superior long-term modeling.

% \FloatBarrier
\section{Conclusion}
In this paper, we propose a novel framework Code$\times$KT for boosting mainstream attention-based KT methods for programming scenario.
% , a novel framework designed to bridge the gap between explicit code semantic evolution and implicit collaborative behavioral signals in PKT.
% By adapting DCW to quantify iterative refinement trajectories and introducing a QRoPE Modulation mechanism for feature fusion, Code$\times$KT effectively captures the fine-grained "delta" information and latent dependencies inherent in programming learning.
By introducing DCW to quantify iterative refinement trajectories, a TRM to amplify meaningful "delta" information, and a DCW-based regularization loss to preserve proportional semantic distances in learned representations, together with a QRoPE mechanism for collaborative-semantic information fusion, Code$\times$KT effectively captures the fine-grained "delta" information and implicit dependencies inherent in learning process.
% Extensive experiments across four real-world datasets demonstrate that Code$\times$KT consistently enhances various attention-based KT models, achieving new state-of-the-art performance. Visualization studies further confirm the framework's capability in identifying semantically salient refinements and polishing the attention distributions.
% Overall, Code$\times$KT provides an efficient solution for diagnostic assessment in intelligent programming education systems.
For future work, we plan to extend Code$\times$KT to other KT architectures beyond attention-based models, such as graph neural networks and recurrent neural networks, to further extend the generalizability of our framework.

% \begin{acks}
% This work is supported by the Outstanding Innovative Talents Cultivation Funded Programs 2025 of Renmin University of China. This research was supported by HUAWEI's AI Hundred Schools Program and was carried out using the Ascend AI technology stack.
% We thank all authors for their contributions. Shuaishuai Zu led the method design, experiments, and manuscript writing. Jihao Zhao contributed to the experimental analysis and manuscript revision. Biao Qin supervised the research and provided guidance throughout the project.
% \end{acks}
\section{Ethical Considerations}
This work uses IBM Project CodeNet~\cite{puri2021codenet}, a publicly released programming corpus, and does not collect additional personal data. Code$\times$KT predicts next-problem correctness for programming knowledge tracing and is intended for research on adaptive practice rather than high-stakes decisions about individual learners.

\begin{acks}
This work is supported by the Outstanding Innovative Talents Cultivation Funded Programs 2025 of Renmin University of China. This research was supported by HUAWEI's AI Hundred Schools Program and was carried out using the Ascend AI technology stack.
We thank all authors for their contributions. Shuaishuai Zu led the method design, experiments, and manuscript writing. Jihao Zhao contributed to the experimental analysis and manuscript revision. Biao Qin supervised the research and provided guidance throughout the project.
\end{acks}


\bibliographystyle{ACM-Reference-Format}
\balance
\bibliography{sample-base}

\end{document}